\documentclass[conference]{IEEEtran}
\IEEEoverridecommandlockouts
\usepackage{cite}
\usepackage{amsmath,amssymb}
\usepackage{graphicx}
\usepackage{booktabs}
\usepackage{multirow}
\usepackage{xcolor}
\usepackage{tikz}
\usetikzlibrary{arrows.meta,positioning,fit,calc,decorations.pathreplacing,shapes.multipart,backgrounds}
\usepackage[hidelinks]{hyperref}
\hypersetup{pdfauthor={},pdftitle={ReCXL: Characterizing Redis on CXL Memory with Metadata-Aware Placement},pdfcreator={},pdfproducer={}}

\newif\ifshowtodos\showtodostrue

\newcommand{\sys}{our framework}
\newcommand{\x}{$\times$}
\def\BibTeX{{\rm B\kern-.05em{\sc i\kern-.025em b}\kern-.08em T\kern-.1667em\lower.7ex\hbox{E}\kern-.125emX}}

\begin{document}
\bstctlcite{IEEEexample:BSTcontrol}

\title{Where Should Your Keys Live? Metadata-Aware Placement for Redis on CXL Memory}

\author{\IEEEauthorblockN{Anonymous Author(s)}
\IEEEauthorblockA{Paper under double-blind review}}
\author{
\IEEEauthorblockN{
Duo Zhang, Younghoon Min, Jongryool Kim}
\IEEEauthorblockA{
SK hynix America\\
San Jose, CA, USA\\
}
}

\maketitle

\begin{abstract}
Expanding Redis memory capacity with CXL requires placement policies that account for access latency, not just available bandwidth. We evaluate Redis on real CXL hardware and find that Linux NUMA interleaving does not translate the additional CXL bandwidth into substantial gains in peak throughput. At server saturation, equal DRAM-CXL interleaving delivers approximately 13\% less throughput than DRAM-only placement. Increasing the CXL share to 75\% yields throughput within 3\% of CXL-only placement, with some cases performing worse despite retaining a DRAM allocation. These observations motivate separating latency-sensitive indexing metadata from string values rather than treating all Redis allocations uniformly. We present a metadata-aware placement mechanism that retains indexing metadata in DRAM and distributes string values across DRAM and CXL subject to a configurable soft DRAM budget. Our work implements this policy through a DevDAX-backed userspace allocator without kernel modifications. With the same DRAM footprint as equal interleaving, it achieves 94.9-97.5\% of DRAM-only throughput, compared with 86.0-88.3\% for interleaving. It also exceeds equal interleaving throughput while using half as much DRAM. These results demonstrate that metadata-aware placement can make more effective use of limited DRAM when scaling Redis capacity with CXL.

\end{abstract}

\section{Introduction}

In-memory key--value stores such as Redis~\cite{redis} back caching, session, feature, and metadata services in nearly every cloud~\cite{atikoglu2012workload}. Their datasets keep growing, while DRAM capacity per server is bounded by the number of DDR channels per socket and DIMMs per channel, and memory is a
dominant share of server cost~\cite{li2023pond,berger2023design,lagar2019software}. Operators are therefore forced either to shard across more servers than compute requires or to cap dataset size.

Compute Express Link (CXL)~\cite{cxlspec,das2024introduction,das2023invited} memory modules (CMMs) change this trade-off: a Type-3 memory expander attached over PCIe adds hundreds of gigabytes of cache-coherent, load/store
addressable memory---and additional memory bandwidth---to a socket~\cite{sun2023demystifying,tang2024exploring,liu2024exploring}. The price is latency: a CXL load crosses the PCIe/CXL controller and is markedly slower than a local DRAM access, with a wide spread across devices~\cite{sun2023demystifying}. For Redis, whose requests are short
and dominated by memory latency, this is not a detail.

The default way to use a CMM is to online it as a CPU-less NUMA node (\emph{system-ram} mode) and let the kernel place pages by policy---membind, page interleave, or weighted interleave~\cite{numapolicy}. Measuring Redis on a real CXL platform, we find that such hybrid configurations are a poor compromise. Once the server saturates, placing 25\%, 50\%, and 75\% of the pages on CXL retains only 94\%, 87\%, and 79\% of DRAM-only throughput, against 77\% for CXL-only: with half of the data on CXL, Redis already suffers 51--61\% of the CXL-only loss, and with 75\% it is within 3\% of CXL-only---and in several configurations it is even slower than placing everything on CXL. Moreover, the extra bandwidth that the CMM contributes is of little use: no hybrid configuration meaningfully exceeds DRAM-only peak throughput, because a Redis instance moves only about a kilobyte per request and is far from bandwidth-bound---consistent with observations that non-bandwidth-bound workloads rarely benefit
from (weighted) interleaving~\cite{liu2024dissecting}.

To understand the reason, we analyze Redis at the granularity of individual memory objects. We trace every object touched on the lookup path, replay the
traces under page-granular and object-granular placements with a cache model calibrated by host measurements, and cross-check with cache-simulated profiling of real execution. The analysis pinpoints a mismatch between how the OS places memory and how Redis uses it. A GET walks a chain of 4--5 \emph{dependent} loads through small indexing objects (bucket slot, dictionary entry, key, object header) before it streams the value. Page interleaving is oblivious to this structure: it puts roughly half of these metadata objects on CXL, where each miss pays the full CXL latency and cannot be overlapped. The value copy, in contrast, is sequential and enjoys memory-level
parallelism. Metadata is therefore the latency-critical, CXL-intolerant part of the dataset even
though it is small.

Building on this, we present \sys{}, which makes Redis place memory by \emph{object class} rather than by page. \sys{} exposes the CMM as a DevDAX character device and
manages it with a user-space allocator whose own metadata lives in DRAM; Redis keeps all indexing metadata in DRAM and places string payloads in DRAM or CXL according to a soft DRAM budget. No
kernel modification is needed, and fork-based persistence remains consistent even though DevDAX mappings are shared with child processes.

This paper makes three contributions:
\begin{itemize}
\item A characterization of Redis on a real DRAM+CXL platform under membind and (weighted) interleave policies 
\item \sys{}, a metadata-aware placement mechanism with a soft-budget policy and a DevDAX-backed
  allocator with out-of-band metadata and fork-consistent snapshots.
\item An evaluation on the CXL platform showing that \sys{} reduces the throughput loss of 1:1 and 1:3 interleaving by 2.3--5.3\x{} and 1.7--3.3\x.
\end{itemize}
\section{Background}
\label{sec:bg}

\subsection{CXL Memory and Placement Modes}
A CMM is enumerated by the CXL driver as a memory region that can be exposed in two
ways~\cite{kernelcxl}. 
In \emph{system-ram} mode the region is onlined to the buddy allocator as a
CPU-less NUMA node; applications are oblivious, and placement is decided per page by NUMA policies:
\emph{membind} restricts allocations to a set of nodes, \emph{interleave} spreads pages round-robin,
and \emph{weighted interleave} (Linux~6.9+) spreads them N:M across nodes~\cite{numapolicy}. 
In \emph{devdax} mode the region becomes a character device (\texttt{/dev/daxX.Y}) that a process maps
directly with \texttt{mmap}; mappings must be \texttt{MAP\_SHARED} and aligned to the device
alignment (typically 2\,MB). DevDAX gives the application full control over what lives in
CXL---at the cost of managing that memory itself. We call a system-ram configuration with N\% of
the pages on CXL \emph{Hybrid-N} (weighted interleave 3:1, 1:1, and 1:3 for N=25, 50, 75).

\begin{figure}[t]
\centering
\begin{tikzpicture}[font=\scriptsize,
  box/.style={draw, rounded corners=1pt, align=center, inner sep=2pt},
  link/.style={{Latex[length=1.5mm]}-{Latex[length=1.5mm]}, thick}]
\node[box, fill=green!20, minimum width=17mm, minimum height=7mm] (c0) at (0,0) {Cores\\(Redis server)};
\node[box, fill=white, font=\tiny, minimum height=4mm] (imc0) at (-14mm,0) {IMC};
\node[box, fill=white, font=\tiny, minimum height=4mm] (pcie0) at (-14mm,-7.5mm) {PCIe};
\node[box, fill=white, font=\tiny, minimum height=4mm] (cxlp) at (0,-7.5mm) {CXL port};
\begin{scope}[on background layer]
\node[draw, rounded corners=2pt, fill=yellow!22, fit=(c0)(imc0)(pcie0)(cxlp), inner sep=2mm, yshift=1.6mm, inner ysep=3.6mm] (s0) {};
\end{scope}
\node[font=\scriptsize\bfseries, anchor=north] at (s0.north) {Socket 0 (NUMA node 0)};
\node[box, fill=orange!35, text width=10mm] (dram0) at (-31mm,0) {DDR5\\32\,GB\\{\tiny 24\,GB usable}};
\draw[link] (dram0) -- (imc0);
\node[box, fill=green!10, minimum width=12mm, minimum height=7mm] (c1) at (29mm,0) {Cores\\(unused)};
\node[box, fill=orange!15, font=\tiny] (dram1) at (29mm,-8.5mm) {DDR5};
\begin{scope}[on background layer]
\node[draw, rounded corners=2pt, fill=yellow!8, fit=(c1)(dram1), inner sep=2mm, yshift=1.6mm, inner ysep=3.6mm] (s1) {};
\end{scope}
\node[font=\scriptsize\bfseries, anchor=north] at (s1.north) {Socket 1};
\draw[link] (s0.east |- c0) -- node[above, font=\tiny] {UPI} (s1.west |- c0);
\node[box, fill=blue!15, minimum width=36mm, minimum height=9mm] (cmm) at (4mm,-24.5mm)
  {\textbf{CXL Type-3 CMM}, 128\,GB prototype\\[0.3mm]
   {\tiny \textbf{system-ram:} CPU-less NUMA node 3}\\
   {\tiny \textbf{devdax:} \texttt{/dev/daxX.Y}, mapped by \textsc{ReCXL}}};
\draw[link] (cxlp) -- node[right, font=\tiny] {CXL.mem} (cxlp |- cmm.north);
\node[box, fill=purple!15, font=\tiny] (nic) at (-31mm,-17mm) {ConnectX-7\\400\,Gb/s NIC};
\draw[link] (pcie0) |- (nic.east);
\node[box, fill=gray!10, font=\tiny] (cli) at (-31mm,-26.5mm) {Client host\\(YCSB)};
\draw[link] (nic) -- (cli);
\end{tikzpicture}
\vspace{-1mm}
\caption{Schematic of our CXL hardware platform. The same CMM is exposed either as a CPU-less NUMA
node (system-ram) or as a DevDAX device used by \sys{}.}
\label{fig:hw}
\vspace{-4mm}
\end{figure}
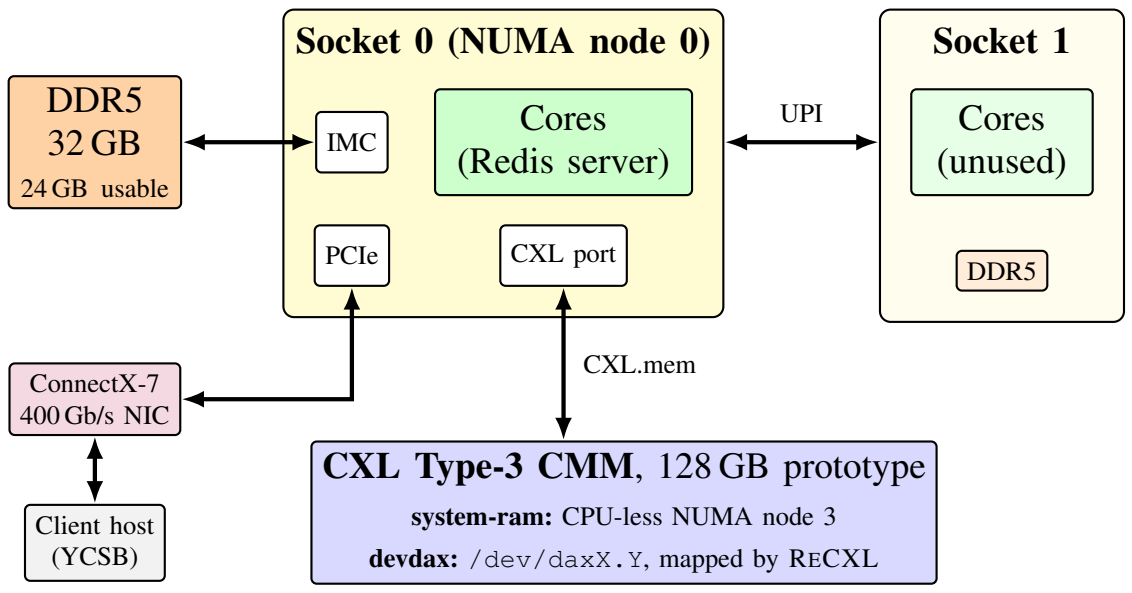

\textbf{Our CXL platform.} Fig.~\ref{fig:hw} shows the topology of the hardware used throughout
this paper. The Redis server runs on the cores of socket~0 (NUMA node~0) of a dual-socket Intel
Xeon~6 (Granite Rapids) host, whose local DDR5 provides 32\,GB, 24\,GB of it usable. A 128\,GB
prototype CXL Type-3 CMM without cores is attached to socket~0 over CXL. We expose it either as
CPU-less NUMA node in system-ram mode (DRAM-only, CXL-only, and Hybrid-N) or as a DevDAX device
(\sys{}), so all schemes use the same physical device. Socket~1 stays idle, and the YCSB clients run
on a separate host connected through 400\,Gb/s ConnectX-7 NICs.

\subsection{Redis Memory Organization}
\label{sec:redismem}
\begin{figure}[t]
\centering
\begin{tikzpicture}[font=\scriptsize,
  meta/.style={draw, fill=orange!25, rounded corners=1pt, minimum height=6.5mm, minimum width=10.5mm, align=center, inner sep=1pt},
  val/.style={draw, fill=gray!30, rounded corners=1pt, minimum height=6.5mm, align=center, inner sep=1.5pt},
  dep/.style={-{Stealth[length=1.5mm]}, thick}]
\node[meta] (b) at (0,0) {bucket\\slot, 8\,B};
\node[meta] (e) at (14.5mm,0) {dictEntry\\24\,B};
\node[meta] (k) at (29mm,4.2mm) {key sds\\$\sim$32\,B};
\node[meta] (r) at (29mm,-4.2mm) {robj\\16\,B};
\node[val, minimum width=26mm] (v) at (55mm,-4.2mm) {value payload\\$\sim$1.1\,KB (18 lines)};
\draw[dep] (b) -- node[above, font=\tiny] {1} (e);
\draw[dep] (e.east) -- node[above, font=\tiny] {2} (k.west);
\draw[dep] (e.east) -- node[below, font=\tiny] {2} (r.west);
\draw[dep] (r) -- node[above, font=\tiny] {3} (v);
\node[font=\tiny, align=left, anchor=west] at (36mm,4.2mm) {chained entries add hops;\\key compare overlaps robj load};
\draw[decorate, decoration={brace, amplitude=3pt}] ($(b.north west)+(0,4.6mm)$) -- node[above=2pt] {indexing metadata: 4--5 \emph{dependent} misses per GET} ($(k.north east)+(0,0.6mm)$);
\draw[decorate, decoration={brace, amplitude=3pt, mirror}] ($(v.south west)+(0,-0.8mm)$) -- node[below=2pt] {sequential, prefetched (MLP)} ($(v.south east)+(0,-0.8mm)$);
\begin{scope}[yshift=-17mm]
\foreach \i in {0,2,4,6,8,10} {
  \node[draw, fill=blue!12, minimum width=6.4mm, minimum height=3.2mm, inner sep=0] at (\i*6.8mm, 0) {\tiny DRAM};
}
\foreach \i in {1,3,5,7,9} {
  \node[draw, fill=red!18, minimum width=6.4mm, minimum height=3.2mm, inner sep=0] at (\i*6.8mm, 0) {\tiny CXL};
}
\node[anchor=north west, font=\tiny, align=left, text width=75mm] at (-3.4mm,-2.2mm) {Page interleave 1:1: jemalloc slab pages holding entries, keys and robjs alternate between tiers, so each of the dependent metadata hops lands on CXL with $p\approx0.5$.};
\end{scope}
\end{tikzpicture}
\caption{The GET critical path in Redis and why page interleaving hurts it.}
\label{fig:chain}
\end{figure}
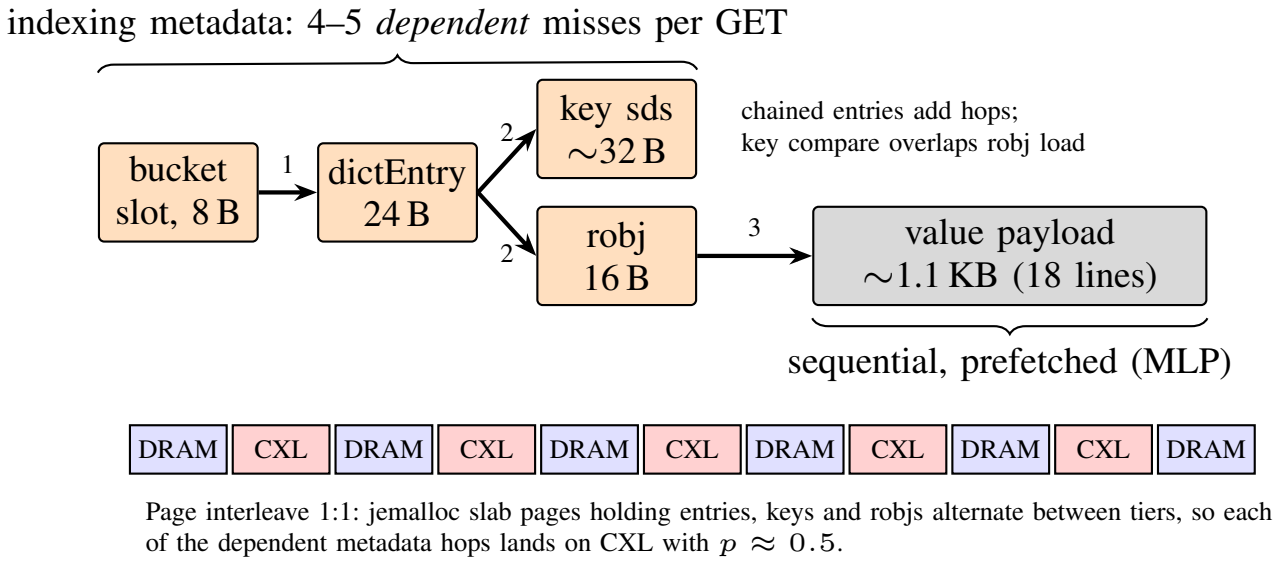

\textbf{Keyspace.} Each Redis database is a pair of chained hash tables (Fig.~\ref{fig:chain}): the
main dictionary maps keys to values and the \emph{expires} dictionary maps keys with a TTL to their
deadline, sharing the key strings. A dictionary owns two power-of-two bucket arrays of 8\,B pointers
so that it can rehash incrementally; a bucket heads a singly-linked chain of \texttt{dictEntry}s
(24\,B: key pointer, value pointer, next pointer).

\textbf{Keys and objects.} Keys are \texttt{sds} strings: a 3--17\,B header (length, capacity,
type) followed by the bytes. Values are \texttt{robj}s, a 16\,B header holding a 4-bit type, a
4-bit encoding, 24 bits of LRU/LFU state, a reference count, and a data pointer. Strings use three
encodings: \texttt{INT} (stored in the pointer), \texttt{EMBSTR} ($\leq$44\,B, header and payload in
one allocation), and \texttt{RAW} (header pointing to a separate \texttt{sds} payload). Aggregate
types add their own internal indexes (listpacks, quicklists, skiplists, hash tables).

\textbf{Allocation.} Every object, whatever its role, comes from one jemalloc~\cite{evans2006scalable} heap.
jemalloc rounds requests to size classes and packs same-class objects into shared slab pages, so
entries, keys, headers, and value payloads are interleaved across the same address ranges, and a
4\,KB page typically holds dozens of small metadata objects. Client query and output buffers, the
replication backlog, and scripting state are allocated from the same heap but are small for
key--value workloads.

\textbf{Access path and footprint.} A GET hashes the key, reads the bucket slot, walks the entry
chain comparing keys, reads the \texttt{robj}, and copies the payload into the client's output
buffer; a SET performs the same lookup before replacing the value. Only the last step touches the
data; every preceding step dereferences a pointer loaded by the previous one. For the 4M YCSB
records used in this paper (1\,KB string values), metadata takes 318\,MB (79.5\,B per key: bucket
slot, entry, key, and header) and value payloads 5.12\,GB, i.e., metadata is 5.9\% of the footprint.

\section{Characterizing Redis on Hybrid Memory}
\label{sec:char}

\subsection{Methodology}
\label{sec:method}
Our characterization works at two levels (Table~\ref{tab:platform}). \emph{End-to-end hardware
measurements} on the platform of Fig.~\ref{fig:hw} quantify how placement affects Redis throughput
and latency (\S\ref{sec:hwchar}). \emph{Object-level profiling} then explains the result: it
attributes the added latency to the individual objects on the lookup path, which page-level
statistics cannot do because metadata and values share pages (\S\ref{sec:objchar}).

\begin{table}[t]
\centering
\caption{Experimental platform and workload configuration.}
\label{tab:platform}
\resizebox{\columnwidth}{!}{
\begin{tabular}{lll}
\hline
\textbf{Component} & \textbf{Hardware runs} & \textbf{Trace replay} \\
\hline
Application & Redis 8.0.5 & Redis 8.0.5 \\
CPU & Intel Xeon 6 (Granite Rapids), dual socket & -- \\
Memory & 32\,GB DRAM (24\,GB usable) + 128\,GB CXL Type-3 CMM & LLC model + DRAM/CXL latency \\
NIC & NVIDIA ConnectX-7, 400\,Gb/s & -- \\
CXL Interface & System-RAM / DevDAX & page / object placement \\
Memory Policies & DRAM, CXL, Hybrid-25/50/75, \sys{}-25/50/75 & + \sys{}-all \\
Workloads & YCSB A, B, C & YCSB A, B, C \\
Key Distribution & Uniform & Zipfian; uniform (C) \\
Record Count & 12,000,000 & 4,000,000 \\
Operation Count & 1,000,000 & 1,000,000 \\
Value Size & 1 KB (1 field) & 1 KB (10 fields)$^\dagger$ \\
Client Threads & 1, 2, 4, 8, 16, 32, 64 & 8 \\
Deployment & Separate server and client hosts & -- \\
\hline
\end{tabular}
}
\\[2pt]
\vspace{-10pt}
\end{table}

\textbf{Hardware measurements.} The Redis server is pinned to the CPUs of socket~0, and the
YCSB~\cite{cooper2010benchmarking} client runs on the remote host. \emph{Placement control:}
DRAM-only and CXL-only bind the server's memory to node~0 or cxl node, and Hybrid-25/50/75 use weighted
interleave with DRAM:CXL weights of 3:1, 1:1, and 1:3; \sys{} maps the CMM in devdax mode
(\texttt{/dev/dax12.0}), and \sys{}-N is given the DRAM footprint of Hybrid-N (\S\ref{sec:evalhw}).
\emph{Procedure:} every run starts a fresh server under the policy, loads 12M records with 1\,KB
values using 32 loader threads, records the per-node footprint with \texttt{numastat} (or the
allocator counters for \sys{}), runs 1M operations, and stops the server. We run YCSB A (50\%
reads, 50\% updates), B (95/5), and C (read-only) with uniform keys and 1--64 client threads.
\texttt{numastat} confirms the intended splits of the 18.3\,GB dataset (e.g., 9.48\,GB per node for
Hybrid-50). \emph{Metrics:} we report YCSB throughput and per-operation average and p99 latency,
normalized to DRAM-only. We call 8--32 client threads the \emph{server-bound regime}: below it, the
network round trip dominates and all placements perform alike; we summarize this regime by the
geometric mean over its thread counts.

\textbf{Object-level profiling.} We combine four instruments, all driven by the same YCSB
workloads.
\textbf{(1) Lookup-path tracing.} An instrumented Redis build records, for every key lookup, the
address and size of each object it touches---bucket slot, every \texttt{dictEntry} and key in the
chain, the \texttt{robj}, and, for reads, the value payload copied into the reply---reflecting the
exact jemalloc layout that a kernel NUMA policy sees. We trace YCSB A--C over 4M records stored
with the string data model of our YCSB binding (\S\ref{sec:ycsb}), where an update of one field is
a GET followed by a SET.

\textbf{(2) Placement replay.} We replay the traces under page-granular policies, assigning each
4\,KB virtual page to a tier round-robin by weight as the kernel does, and under object-granular
placements. A shared LLC (32\,MB, 16-way, LRU) filters accesses. Lines of one object are fetched in
parallel; objects on the dependence chain are serialized, except that the key compare overlaps the
speculative load of the \texttt{robj} (both pointers come from the same entry):
\begin{equation}
T = L_b + \textstyle\sum_{i} L_{e_i} + \max(L_{k}, L_{r}) + L_{v,1} + \textstyle\sum_{j>1} t_{v,j},
\label{eq:path}
\end{equation}
where $L$ is the latency of the object's slowest line (hit 30\,ns, DRAM 110\,ns, CXL 250\,ns) and
later value lines stream at $t$=1.5\,ns (DRAM) or 3\,ns (CXL). We sweep the CXL latency over
214--394\,ns and the LLC over 16--128\,MB to cover the device variation reported in~\cite{sun2023demystifying}.

\textbf{(3) Cache-simulated profiling.} We run unmodified Redis under callgrind~\cite{nethercote2007valgrind}
and attribute LLC read misses to call paths for 200K GETs (253K keys, 8\,MB simulated LLC, which
preserves the metadata-to-LLC ratio of the full dataset).

\textbf{(4) Host calibration.} A microbenchmark compares a chain of dependent loads with the same
chain followed by a 1\,KB copy, measured back to back. Instruments (1)--(2) attribute latency to objects under any
placement; (3) and (4) check the replay's two key assumptions: where the misses occur and how much
a value copy costs relative to a dependent load.

\subsection{Hardware Characterization}
\label{sec:hwchar}

\begin{figure}[t]
\centering
\includegraphics[width=\columnwidth]{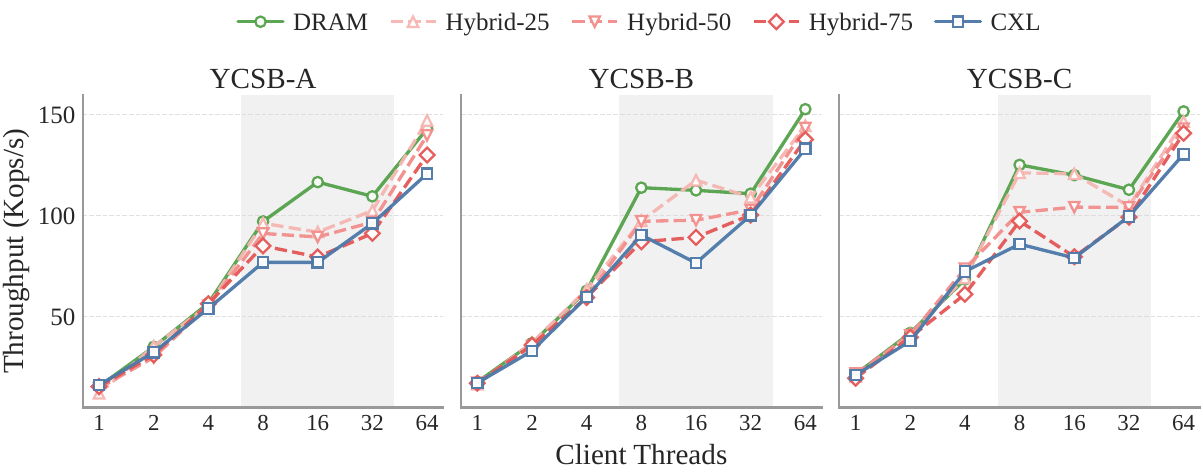}
\vspace{-6mm}
\caption{Redis throughput on the CXL platform under NUMA placement policies (12M records, 1\,KB
values, uniform keys). Shaded: server-bound regime (8--32 threads).}
\label{fig:hwthreads}
\vspace{-3mm}
\end{figure}

\textbf{Finding 1: Once Redis is server-bound, hybrid placement degrades steeply.}
Fig.~\ref{fig:hwthreads} shows throughput versus client threads. With 1--4 threads the client and
network round trip ($\sim$45--60\,$\mu$s per request) dominate and all placements perform alike.
From 8 threads on, the server is the bottleneck and placement matters. Over 8--32 threads,
Hybrid-25, -50, and -75 retain 94\%, 87\%, and 79\% of DRAM-only throughput (geometric mean over
YCSB A--C), and CXL-only 77\%.

\textbf{Finding 2: Half of the data on CXL already costs most of the CXL-only penalty.}
Hybrid-50 loses 14\%, 12\%, and 13\% of throughput on YCSB A, B, and C, which is 61\%, 55\%, and
51\% of the loss of CXL-only, while keeping half of the data in DRAM. Hybrid placement is also
erratic and can even be \emph{slower} than CXL-only (e.g., YCSB-A at
32 threads: 91.3 vs.\ 96.2\,Kops/s for Hybrid-75; YCSB-C at 4 threads: 61.2 vs.\ 72.4\,Kops/s).

\textbf{Finding 3: The bandwidth that the CMM adds does not turn into throughput.} Interleaving spreads
traffic over DRAM and CXL channels, yet no hybrid configuration meaningfully exceeds DRAM-only:
the best peak gain is 3\% (Hybrid-25 on YCSB-A at 64 threads), and in the server-bound regime the
only gain is below 1\% (Hybrid-25 on YCSB-C at 16 threads). At 150\,Kops/s with 1\,KB values Redis moves well under
1\,GB/s, a small fraction of one DDR5 channel; it is latency-bound, so interleaving only exposes
the CMM's latency~\cite{liu2024dissecting}.

\subsection{Object-Level Analysis: Why Hybrid Placement Hurts}
\label{sec:objchar}
\begin{figure}[t]
\centering
\includegraphics[width=0.92\columnwidth]{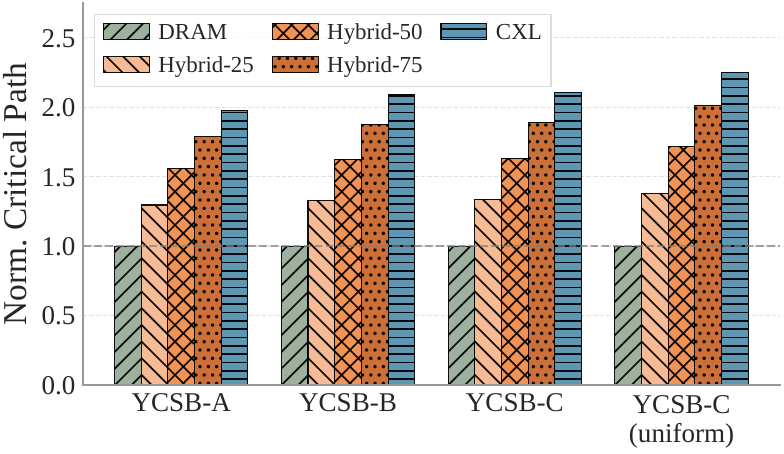}
\vspace{-3mm}
\caption{Calibrated replay: critical path of a key access under page placement, normalized to
DRAM-only.}
\label{fig:charpath}
\vspace{-3mm}
\end{figure}

Throughput alone does not show \emph{which} accesses suffer. We first validate the replay against
the hardware (Fig.~\ref{fig:charpath}): it predicts that Hybrid-50 incurs 57\% of the CXL-only
penalty on YCSB-C, against 51--61\% measured (Finding~2).

\begin{figure}[t]
\centering
\includegraphics[width=0.92\columnwidth]{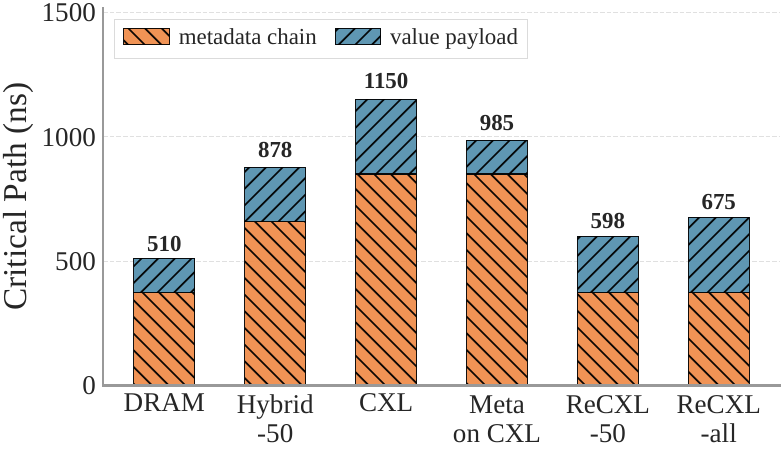}
\vspace{-3mm}
\caption{Breakdown of the YCSB-C (uniform) critical path into metadata chain and value payload.}
\label{fig:charbreak}
\vspace{-3mm}
\end{figure}

\textbf{Finding 4: The slowdown comes from metadata, not from values.}
Fig.~\ref{fig:charbreak} splits the critical path. Hybrid-50 adds 368\,ns over DRAM on YCSB-C
(uniform); 284\,ns of it (77\%) are spent on the metadata chain and only 82\,ns on the value; the
metadata share is 77.5--77.6\% for every workload. A key access incurs 3.4 metadata LLC misses on
YCSB-C (5.1 with uniform keys), and 64\% of the accesses (94\% uniform) touch CXL at least once on
the metadata chain. In a control experiment, placing \emph{only} metadata on CXL---5.9\% of the
bytes---costs 1.82\x{} (1.93\x{} uniform), more than placing all values, 94\% of the bytes, on CXL
(1.28\x, 1.32\x{} uniform): per byte, metadata is over 40\x{} as sensitive to CXL as values.

\begin{table}[t]
\centering
\caption{LLC read misses of 200K GETs under callgrind, by call path.}
\label{tab:cg}
\resizebox{\columnwidth}{!}{
\begin{tabular}{llrr}
\hline
\textbf{Path} & \textbf{Objects} & \textbf{LLC misses} & \textbf{Share} \\
\hline
\texttt{dictFind} (bucket, entries) & metadata & 378.6K & 13.4\% \\
\texttt{dictSdsKeyCompare} & metadata (key) & 223.8K & 7.9\% \\
\texttt{lookupKey} (header) & metadata (\texttt{robj}) & 116.5K & 4.1\% \\
\texttt{addReplyBulk}$\rightarrow$\texttt{memcpy} & value payload & 2,109.2K & 74.6\% \\
\hline
Total & & 2,828.4K & 100\% \\
\hline
\end{tabular}
}
\vspace{-10pt}
\end{table}

\textbf{Finding 5: Miss counts misattribute the cost; dependence decides it.}
Under callgrind (Table~\ref{tab:cg}), the value copy causes 74.6\% of the LLC misses and the lookup
only 25.4\%; a miss-count view would point at the values. However, value lines are consecutive and
fetched with memory-level parallelism, whereas lookup misses form a pointer chase. Host
calibration quantifies the gap: appending a 1\,KB copy to a chain of dependent loads adds only 0.71
dependent-load latencies (median of five runs, range 0.45--0.83), while each metadata hop costs a
full one. The replay charges the value 1.2 load latencies, i.e., it is conservative with respect to
the benefit of keeping metadata in DRAM.

\textbf{Implication.} Hybrid memory for Redis must be placed by \emph{object class}: indexing
metadata must stay in DRAM while values can absorb CXL latency. Page-granular kernel policies
cannot express this, because entries, keys, headers, and payloads share jemalloc pages
(\S\ref{sec:redismem}) and placement is decided per page.
\section{ReCXL Design}
\label{sec:design}

\begin{figure}[t]
\centering
\begin{tikzpicture}[font=\scriptsize,
  box/.style={draw, rounded corners=1.5pt, align=center, inner sep=2pt},
  arr/.style={-{Stealth[length=1.5mm]}, thick}]
\node[box, fill=orange!20, minimum width=30mm, minimum height=12mm] (ks) at (0,0) {\textbf{Keyspace (DRAM)}\\hash tables, dictEntry, keys,\\robj, expires, small and\\non-string values};
\node[box, fill=yellow!25, minimum width=27mm, minimum height=12mm] (pe) at (45mm,0) {\textbf{Placement engine}\\soft budget $|$ ratio $|$ \ldots\\admission: SET, MSET,\\RDB load, RESTORE};
\node[box, fill=gray!20, minimum width=30mm, minimum height=8mm] (dh) at (0,-15mm) {\textbf{DRAM heap} (jemalloc)\\DRAM-resident payloads};
\node[box, fill=red!12, minimum width=27mm, minimum height=8mm] (ca) at (45mm,-15mm) {\textbf{CXL arena}\\\texttt{/dev/dax0.0}, MAP\_SHARED};
\draw[arr] (ks.east) -- node[above, font=\tiny] {RAW payload} node[below, font=\tiny] {$\ge$64\,B} (pe.west);
\draw[arr] (pe.south west) -- node[above, font=\tiny, sloped] {within budget} (dh.north east);
\draw[arr] (pe.south) -- node[right, font=\tiny] {spill} (ca.north);
\node[box, fill=blue!8, text width=80mm] (zm) at (22.5mm,-26mm) {\textbf{zmalloc router}: \texttt{cxl\_owns(p)} (two compares) sends free/realloc/size of CXL pointers to the DevDAX allocator, everything else to jemalloc};
\node[box, fill=blue!8, text width=80mm, below=1.2mm of zm] (al) {\textbf{DevDAX allocator}: 64\,KB blocks, 52 size classes; descriptors and slab bitmaps in DRAM (never touches CXL lines)};
\node[box, fill=green!12, text width=80mm, below=1.2mm of al] (fk) {\textbf{Fork guard}: free quarantine, copy-before-write, CXL-free child};
\end{tikzpicture}
\vspace{-1mm}
\caption{\sys{} architecture. 
}
\label{fig:arch}
\end{figure}

Fig.~\ref{fig:arch} summarizes \sys{} architecture. It has four parts: object-class placement rules, a
soft-budget placement policy, a DevDAX-backed allocator, and integration with Redis' allocator and
persistence. Because the CMM is used in devdax mode and managed in user space, \sys{} needs no kernel modification and leaves the rest of the system untouched.

\subsection{Object-Class Placement}
\textbf{Always DRAM.} Hash bucket arrays, \texttt{dictEntry}s, key strings, expire tables, \texttt{robj} headers (including those of CXL values, whose refcount and LRU/LFU fields are updated
on every access), \texttt{INT}/\texttt{EMBSTR} strings, values shorter than a threshold (64\,B by
default), non-string types, client buffers, and the CXL allocator's metadata.
\textbf{DRAM or CXL.} The payload of \texttt{RAW} string values. Since an \texttt{robj} points to a separate payload, the header stays in DRAM while the payload moves to CXL, so a lookup traverses only DRAM and touches CXL once, sequentially, when copying the value into the reply.

Placement happens at \emph{admission}, when a value enters the keyspace: \texttt{setKey} (SET, SETEX, SETNX, GETSET, MSET, and SET options), RDB loading, and RESTORE. A value selected for CXL is copied into an exact-size payload allocated from the CXL arena and wrapped in a fresh DRAM header; values that stay in DRAM are stored without copying. Later mutations (APPEND, SETRANGE, SETBIT) go
through Redis' reallocation path, which keeps a payload in its tier.

\subsection{Soft-Budget Placement Policy}
\sys{} places each candidate value of length $\ell$ by one of several policies, switchable at
run time:
\begin{itemize}
\item \textbf{budget} (default): DRAM iff $U_{\mathrm{DRAM}} + \ell \le B$, else CXL. $U_{\mathrm{DRAM}}$
  is the allocator's live DRAM byte count and \emph{includes all metadata}. The budget is soft:
  metadata is never displaced, so DRAM may exceed $B$ as keys are added, and when values are
  deleted or overwritten the freed budget is automatically reused by new values.
\item \textbf{ratio}: a target fraction $\rho$ of value \emph{bytes} in DRAM, via error diffusion:
  each value earns $\rho\ell$ of DRAM credit and goes to DRAM when the credit covers $\ell$; the
  credit is bounded and reset when the policy changes.
\item \textbf{cxl}, \textbf{dram}, \textbf{all}: all eligible values in CXL; everything in DRAM; and
  every allocation from CXL first (the user-space analogue of membind, used as a baseline).
\end{itemize}

\texttt{maxmemory} and eviction apply to DRAM+CXL usage, and \texttt{INFO cxl} reports the split.

\subsection{DevDAX-Backed User-Space Allocator}
\label{sec:alloc}
\sys{} maps the whole device once with \texttt{MAP\_SHARED|MAP\_POPULATE}, reading its size and
alignment from sysfs. The arena is divided into 64\,KB blocks described by a DRAM-resident
descriptor array (32\,B per block, 0.05\% of the capacity). Requests up to 256\,KB are served from
52 size classes (four per power of two, at most 25\% internal fragmentation) carved from slabs of
1--16 blocks chosen to waste at most 1/64; larger requests take runs of blocks. Free runs are kept
in 64 exact-length bins plus a first-fit bin with boundary-tag coalescing, and slab occupancy is
tracked by \emph{out-of-band} bitmaps in DRAM. Consequently, \texttt{malloc} and \texttt{free}
never read or write a CXL cache line---the metadata-in-DRAM principle applied to the allocator
itself---and a forked child can never corrupt the shared mapping through allocator state, which is
copy-on-write in DRAM.

\subsection{Integration with Redis}
\textbf{Allocator routing.} Redis' \texttt{zmalloc} layer tests ownership with two pointer
comparisons against the arena bounds; \texttt{zfree}, \texttt{zrealloc}, and
\texttt{zmalloc\_size} route CXL pointers to the DevDAX allocator. CXL payloads are therefore
first-class: every code path that frees or grows a value---lazy free, eviction, expiration,
\texttt{FLUSHALL ASYNC}, module DMA---works unchanged. Active defragmentation skips CXL pointers.

\textbf{Fork-consistent snapshots.} BGSAVE, AOF rewrite, and full resynchronization rely on
copy-on-write after \texttt{fork}, but DevDAX mappings are shared. While a child is alive, \sys{}
(i) quarantines CXL frees so no block the child may read is reused, (ii) copies a CXL payload
before any in-place write and forbids in-place resizing, and (iii) prevents the child from
allocating or freeing CXL memory. The all baseline, which puts mutable metadata on the
shared mapping, refuses to fork.

\textbf{YCSB binding.}\label{sec:ycsb} The stock YCSB Redis binding stores a record as a hash. We
added a \emph{string} data model that serializes a record into one length-prefixed string value
(the layout targeted by \sys{}), an optional scan index, read-modify-write partial updates, and
reporting of \texttt{INFO cxl}.
\section{Evaluation}
\label{sec:eval}

We evaluate \sys{} on the real CXL platform of \S\ref{sec:method}, with the CMM exposed as a DevDAX
device: end-to-end performance, soft-budget behavior, overhead, and correctness are all measured on
this hardware. Only the comparison at exactly equal CXL shares (\S\ref{sec:evalplace}) uses the
calibrated replay. All \sys{} runs on the hardware (three budgets, three workloads, seven thread counts), each
preceded by loading 12M records, complete with every operation returning OK. The allocator
counters are consistent in every run: the DRAM and CXL value allocations of each load sum to exactly
12M records, and the live CXL blocks equal CXL allocations minus frees.

With a single client thread, the network round trip dominates request latency (43\,$\mu$s on
YCSB-C with DRAM-only). There, \sys{}-25/50/75 add only 1.1, 1.3, and 2.3\,$\mu$s to the average
read latency, an upper bound on the cost of the mechanism plus the CXL payload access. The
allocator is invoked once per stored value: loading 12M records performs 2.2M--10.1M CXL
allocations, all served by bump allocation, and its metadata stays in DRAM.

\subsection{End-to-End Performance on the CXL Platform}
\label{sec:evalhw}

\begin{figure}[t]
\centering
\includegraphics[width=0.92\columnwidth]{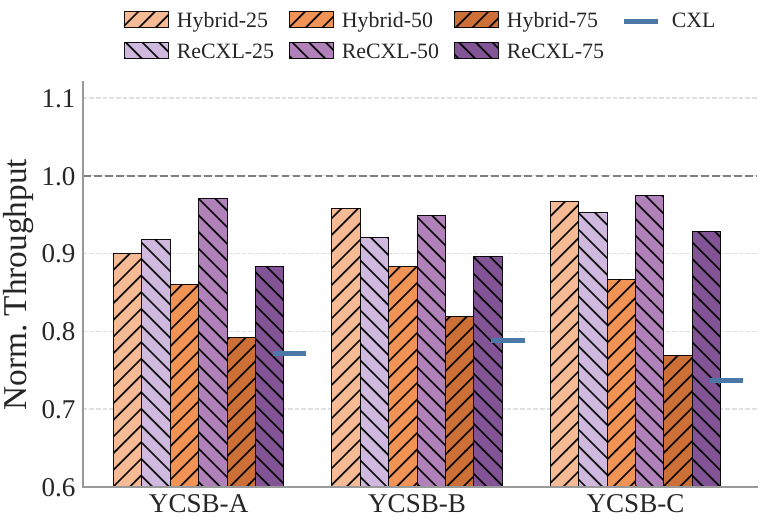}
\vspace{-3mm}
\caption{Throughput at equal DRAM footprint on the CXL platform, normalized to DRAM-only from the
same measurement campaign (geometric mean over 8, 16, and 32 client threads). Hybrid-N and \sys{}-N use
14.2, 9.5, and 4.7\,GB of DRAM for N=25, 50, and 75.}
\label{fig:hwnorm}
\vspace{-3mm}
\end{figure}

\textbf{Configuration.} DRAM is the scarce resource, so we compare at equal DRAM footprint:
\sys{}-N receives a DRAM budget (13.9, 8.2, and 2.7\,GB) such that, together with the metadata,
its measured DRAM usage after loading (14.3, 9.4, and 4.7\,GB) is within 1.3\% of that of Hybrid-N.
The remaining values---2.3, 6.4, and 10.4\,GB---are served from the CMM, as confirmed by the
allocator counters (e.g., 6.19M of the 12M values in CXL for \sys{}-50). Hybrid/CXL and \sys{} were
measured in separate campaigns, so each is normalized to a DRAM-only run from its own campaign.
The measured prototype implements the placement policy of \S\ref{sec:design} with a simpler CXL
arena (bump allocation with free-list reuse) in place of the size-class allocator of \S\ref{sec:alloc}.

\textbf{Results.} Fig.~\ref{fig:hwnorm} shows the server-bound regime. At 9.5\,GB of DRAM,
\sys{}-50 loses 2.9\%, 5.1\%, and 2.5\% of throughput on YCSB A, B, and C, versus 14.0\%, 11.7\%, and
13.3\% for Hybrid-50---a 2.3--5.3\x{} smaller loss. At 4.7\,GB, \sys{}-75 loses 7.1--11.7\% versus
18.1--23.1\% for Hybrid-75 and 21.2--26.3\% for CXL-only, and it outperforms Hybrid-50, which uses
twice as much DRAM, on all three workloads. At 16 threads, \sys{}-50's average read latency
(98--103\,$\mu$s) is that of DRAM-only (100--114\,$\mu$s), whereas Hybrid-50 takes 139--166\,$\mu$s. Read p99 latency rises over DRAM-only by 7--10\% for \sys{}-75 versus 11--23\% for Hybrid-75;
at the 50\% share, queuing dominates p99 and both stay within 13\%.
With the largest budget, \sys{}-25 performs on par with Hybrid-25 (4.7--8.2\% vs.\ 3.3--9.9\% loss),
since only 14\% of its data is on CXL. That its loss slightly exceeds \sys{}-50's is within run-to-run variation
(individual normalized points range from 0.86 to 1.14). Under YCSB-A's
updates, the soft budget is visible: DRAM is above budget because of metadata, so updated values
are admitted to CXL (CXL usage of \sys{}-50 grows from 6.73 to 6.99\,GB while DRAM shrinks).

\subsection{Placement Efficiency at Equal CXL Capacity}
\label{sec:evalplace}
The calibrated replay isolates placement at exactly equal CXL shares. On YCSB-C, \sys{}-25/50/75
cost 1.07\x, 1.15\x, and 1.23\x{} in critical path versus 1.33\x, 1.63\x, and 1.89\x{} for
Hybrid-25/50/75 (all values in CXL: 1.28\x{} vs.\ 2.10\x{} for CXL-only); across YCSB A--C \sys{} adds
3.9--4.5\x{} less latency, and over CXL latencies of 214--394\,ns and LLCs of 16--128\,MB \sys{}-50
stays within 1.12--1.33\x{} while Hybrid-50 spans 1.45--2.44\x. These results show that at the same CXL share, keeping Redis metadata in DRAM reduces critical-path latency across workloads and consistently outperforms interleaving across the tested CXL latencies and LLC capacities.

\subsection{Soft-Budget Behavior on the CXL Platform}

\begin{figure}[t]
\centering
\includegraphics[width=0.92\columnwidth]{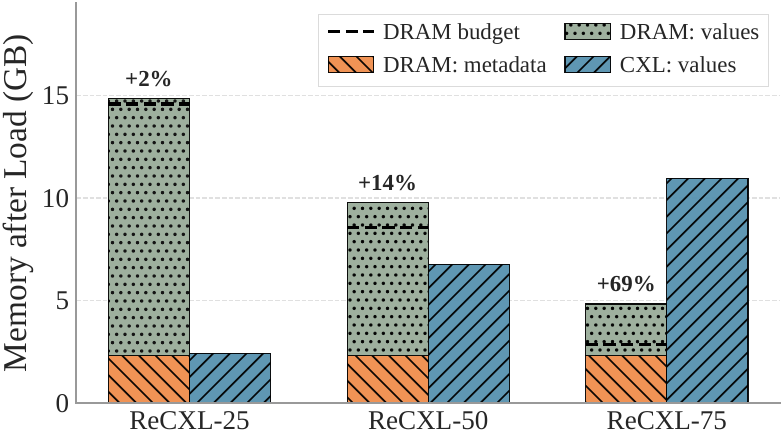}
\vspace{-3mm}
\caption{DRAM and CXL usage of \sys{} after loading 12M records on the CXL platform. Dashed: DRAM
budget $B$; labels: DRAM usage above $B$.}
\label{fig:budget}
\vspace{-3mm}
\end{figure}

Fig.~\ref{fig:budget} shows the allocator counters after loading. The budget sends 81.5\%, 48.4\%,
and 16.2\% of the values to DRAM for \sys{}-25/50/75 and the rest to the CMM. The metadata is the
same 2.33\,GB (194\,B per key) in all three configurations and is never displaced: once the budget is
reached, later values go to CXL but their keys, entries, and headers still land in DRAM, so DRAM
exceeds $B$ by 2\%, 14\%, and 69\%---the \emph{soft} part of the budget, which grows with the number
of keys admitted after the budget fills. DRAM values also pay 256\,B of jemalloc size-class
rounding each, which CXL payloads avoid. During YCSB-A, whose updates overwrite values, \sys{}-25's
DRAM usage converges to within 13\,KB of $B$, and updated values that no longer fit move to CXL
without migration. The CXL arena's free list reuses 99.97--100\% of the 99K--420K blocks freed by
updates, so CXL usage grows only by the values that the budget moves out of DRAM.


\section{Related Work \& Discussion}
\label{sec:related_work}


\textbf{CXL characterization.} Sun et al.~\cite{sun2023demystifying} measure genuine CXL devices and
propose bandwidth-aware interleaving, and Liu et al.~\cite{liu2024dissecting} show that interleaving
helps only bandwidth-bound workloads; our Finding~3 confirms the latter for Redis on a different
platform. Other studies cover ASIC~\cite{tang2024exploring} and hybrid~\cite{zeng2025performance}
CMMs, interleaving versus tiering~\cite{liu2024exploring}, interference with co-located memory and
storage traffic~\cite{mao2025cxl}, and in-memory DBMSs~\cite{ahn2022enabling,ahn2024examination,weisgut2025cxl}, and
CXL-DMSim~\cite{wang2026cxl} simulates Redis under page interleaving. These works report \emph{how
much} a workload slows down; we attribute Redis' slowdown on real hardware to individual objects,
explaining why hybrid placement can be as slow as CXL-only.

\textbf{Tiered memory management.} Page-based
systems~\cite{agarwal2017thermostat,yan2019nimble,maruf2023tpp,raybuck2021hemem,lee2023memtis,duraisamy2023towards,xiang2024nomad,zhong2024managing}
sample accesses and promote hot pages to DRAM, and Colloid~\cite{vuppalapati2024tiered} balances
the loaded latency of the tiers. For Redis they face two obstacles. First, metadata and values share jemalloc pages, so a page promoted for
its \texttt{dictEntry}s drags values into DRAM, and a page demoted for its values takes metadata
with it. Second, with uniform keys all metadata pages are equally warm, leaving hotness no signal,
and migrations add TLB shootdowns to a latency-bound server. \sys{} needs no
access tracking: the object class alone tells where an object belongs.

\textbf{Object-level and application-aware placement.} X-Mem~\cite{dulloor2016data} places data
structures by profiled access patterns, Soar~\cite{liu2025tiered} places objects by their
profiled performance impact rather than hotness, and AIFM~\cite{ruan2020aifm} gives applications far-memory
pointers; memkind~\cite{memkind} and SMDK~\cite{smdk} expose per-tier heaps, but SMDK steers a
whole Redis heap rather than objects by role. Hybrid PMem key--value stores keep all or part of
their index in DRAM~\cite{xia2017hikv,benson2021viper}. \sys{} shares this insight but targets
volatile CXL memory in an unmodified Redis protocol: it needs no profiling run, no persistence
ordering, and no new pointer types, and it adds the fork consistency that DevDAX's shared mappings
require. CXL co-designs place data for specific applications or devices, such as disaggregated
memory~\cite{gouk2022direct}, vector search~\cite{jang2023cxl,zhang2026tieranns}, and CXL-side
caching~\cite{chen2024icgmm,zhou2026ctxmem}, and Pond~\cite{li2023pond} pools CXL memory across
hosts; \sys{} applies object-aware placement to a general-purpose key--value store.
\section{Conclusion \& Future Work}

We characterize Redis on real CXL hardware and find that conventional DRAM--CXL interleaving can substantially reduce throughput depending on the workload and concurrency level. These results motivate ReCXL, which keeps indexing and object-management metadata in DRAM and places string values across DRAM and CXL under a configurable soft DRAM budget. ReCXL implements this policy in a DevDAX-backed user-space allocator and improves throughput over conventional interleaving without requiring Linux kernel changes.
Future work includes using LFU counters in DRAM-resident object headers to guide value migration between DRAM and CXL. We also plan to extend placement to hashes, sets, and sorted sets by keeping lookup and traversal structures in DRAM while placing payloads in CXL. DevDAX mappings could support value pools shared across hosts through explicit coordination~\cite{li2023pond} or reused across process restarts through recoverable metadata~\cite{ahn2024examination}. Finally, we plan to evaluate whether metadata-aware placement provides similar throughput benefits in applications beyond Redis.
\clearpage
\bibliographystyle{IEEEtran}
\bibliography{ref}
\end{document}